%% file: BCI.tex
\documentclass[lettersize,journal]{IEEEtran}
\usepackage{amsmath,amsfonts}
\usepackage{amsthm}
\usepackage{array}
\usepackage[caption=false,font=normalsize,labelfont=sf,textfont=sf]{subfig}
\usepackage{textcomp}
\usepackage{amssymb}
\usepackage{url}
\usepackage{verbatim}
\usepackage{graphicx}
\usepackage{algorithm}
\usepackage{algpseudocode}
\usepackage{float}
\usepackage{multirow}
\newtheorem{theorem}{Theorem}
\def\BibTeX{{\rm B\kern-.05em{\sc i\kern-.025em b}\kern-.08em
    T\kern-.1667em\lower.7ex\hbox{E}\kern-.125emX}}
\usepackage{balance}
\input{abbreviations}

\begin{document}
\title{Blind Identification of Systematic Linear Block Codes Using Rank-Increment Signatures for Cognitive Radio Systems}

\author{Mostafa Mohammadkarimi and Masoud Ardakani%
\thanks{Mostafa Mohammadkarimi is an independent researcher (e-mail: mostafa.m.karimi@gmail.com).}
\thanks{Masoud Ardakani is with the Department of Electrical and Computer Engineering, University of Alberta, Edmonton, AB, Canada (e-mail: ardakani@ualberta.ca).}}

\markboth{This paper has been submitted to IEEE Transactions on Communications.}%
{How to Use the IEEEtran \LaTeX \ Templates}

\maketitle

\begin{abstract}

Blind identification of channel codes is an important task in cognitive radio systems, where a receiver must infer the coding structure of an unknown transmission without prior knowledge of the transmitter's encoding parameters. This paper proposes a rank-based framework for blind identification of systematic linear block codes over finite fields. The proposed method exploits the rank increments of successively constructed observation matrices to derive a periodic signature that identifies the codeword length and dimension under a suitable rank-richness condition. A finite-observation probability bound is derived to characterize the likelihood of satisfying this condition. The generator matrix is then reconstructed by solving a linear system over the underlying finite field. To resolve competing parameter hypotheses, a candidate-wise reconstruction and validation procedure based on the minimum normalized reconstruction error is developed. The framework is further extended to asynchronous transmissions by jointly searching over candidate codeword lengths and block offsets. To improve robustness against channel errors, spatial diversity is exploited through symbol-wise plurality combining across multiple receive antennas. The effects of residual channel errors and the number of receive antennas on identification performance are evaluated.
\end{abstract}


\vspace{-1.5em}
\section{Introduction}

Cognitive radio systems require the ability to identify and characterize unknown transmissions to support spectrum monitoring, signal interpretation, dynamic spectrum access and \cite{haykin2005cognitive}--\cite{manco2022spectrum}. In non-cooperative communication scenarios, a receiver may have no access to the transmitter configuration and must infer the physical-layer parameters directly from intercepted signals. These parameters include the modulation format, symbol rate, synchronization characteristics, and channel coding scheme. In particular, the channel code plays a fundamental role in determining the structure of transmitted sequences and the redundancy introduced for error detection and correction. Consequently, blind identification of channel codes is an important task in cognitive radio systems, particularly when a receiver must characterize an unknown transmission without prior knowledge of its coding configuration \cite{yang2026efficient}.

Linear block codes are widely employed in digital communication systems, including wireless and satellite communications, to provide error detection and correction through structured redundancy \cite{lin2004error}. In this work, we consider systematic linear block codes over a known finite field $\mathbb{F}_q$, where $q$ is a prime power. A linear block code is characterized by its block length \(n\), dimension \(k\), and generator matrix $\mathbf{G}\in\mathbb{F}_q^{k\times n}$, which together define the mapping between information vectors and transmitted codewords. In particular, a systematic linear block code has a generator matrix of the form \(\mathbf{G}=[\mathbf{I}_k | \mathbf{P}]\), where \(\mathbf{I}_k\) is the \(k\times k\) identity matrix and $\mathbf{P}\in\mathbb{F}_q^{k\times (n-k)}$
denotes the parity submatrix. Blind identification of such codes requires estimating the unknown code parameters and reconstructing the generator matrix from received observations, without prior knowledge of the code configuration. This task is challenging when the codeword boundaries are unknown, only a finite observation sequence is available, or the received symbols are corrupted by noise. These challenges motivate identification methods that exploit the intrinsic algebraic structure of coded sequences rather than relying on a predefined codebook or exhaustive searches over possible generator matrices.


\vspace{-1em}
\subsection{Related Work}
\label{sec:related_work}

Blind identification of linear block codes has been studied using algebraic, statistical, iterative, and learning-based techniques. Early work established rank-based criteria for recognizing binary linear codes from intercepted sequences \cite{valembois2001detection}. Related algebraic methods subsequently addressed the estimation of encoder and interleaver parameters \cite{burel2003blind}, reconstruction of linear and convolutional codes \cite{barbier2006algebraic}, and characterization of forward-error-correction codes through rank properties \cite{barbier2009forward}. These studies established the usefulness of rank-based algebraic criteria for blind code recognition, primarily under noiseless observation conditions.

Subsequent studies extended code reconstruction and identification to noisy observations. Iterative-decoding-based reconstruction of linear block codes was investigated assuming that the code length and synchronization position were known \cite{cluzeau2006block}. The code reverse-engineering problem was further studied, including the number of observed codewords required for successful reconstruction \cite{cluzeau2008code}. Joint estimation of code length and synchronization from noisy intercepted bitstreams was addressed in \cite{cluzeau2009recovering}, while the problem of deciding whether noisy received sequences belong to a specified linear code was considered in \cite{chabot2007recognition}.

Several studies have addressed the blind identification of linear block code parameters and the reconstruction of their structure. A probabilistic approach to estimating the parameters of unknown binary systematic linear block codes and synchronizing the received bitstream was presented in~\cite{sharma2016blind}. In~\cite{li2017blind}, an improved rank-based technique was introduced for code-length estimation, complemented by statistical synchronization estimation and parity-check matrix recovery through dual-vector search. Matrix-based approaches combining Gaussian elimination, column-weight statistics, and averaging were also investigated for estimating the code length and codeword boundaries~\cite{liu2017matrix}. To improve identification under high-error-rate conditions,~\cite{chen2013high} combined matrix-rank information with weight-distribution entropy to estimate the code length and synchronization offset and reconstruct the generator matrix.

Other approaches have explored soft-information-based recognition and alternative algebraic and statistical reconstruction techniques. A fast blind recognition method using soft information to select among candidate channel codes was proposed in \cite{moosavi2014fast}. Association-rule mining has been applied to binary linear block-code reconstruction by estimating code length from column-weight features and identifying parity-check vectors from noisy observations \cite{dai2021blind}. A two-step screening procedure for solving linear error equations over $\mathrm{GF}(2)$ was developed in \cite{liu2021two}. Fast recovery under noisy-channel conditions has also been investigated using error-position detection, Gaussian elimination, and reliability verification \cite{wang2023fast}. More recently, ordered Gaussian elimination and statistical decision rules have been employed to estimate code length and synchronization position \cite{zhang2025ordered}. In contrast, the proposed method exploits rank-increment signatures to jointly identify the block length, dimension, and synchronization offset of unknown systematic linear block codes. 

Recent studies have investigated learning-based channel-code recognition and blind identification. A dual-branch feature-fusion convolutional neural network was proposed for channel-code recognition \cite{ma2026dualbranch}, while a subspace-coding approach was developed for blind identification over a binary symmetric channel \cite{singh2026blind}. Neural architectures have also been applied to blind LDPC-code classification and open-set recognition \cite{liu2026blind,jiang2026openset}. Other studies have addressed blind code-rate recovery for linear block codes \cite{vedantam2026characterization} and learning-based channel-code type recognition \cite{yin2026deep,zhu2026ctn}. In contrast to these classification and code-rate estimation approaches, the proposed method jointly identifies the block length, dimension, and synchronization offset while reconstructing the generator matrix of an unknown systematic linear block code.

\subsection{Contributions}

Existing algebraic methods~\cite{valembois2001detection}--\cite{barbier2009forward}, \cite{li2017blind} construct an interception matrix for each hypothesized block length and detect a code through rank deficiency. This criterion only reveals that a linear dependency exists. Since every multiple of the true length also produces rank deficiency, $n$ must be estimated through normalized-rank minimization~\cite{barbier2009forward} or \ac{gcd} post-processing~\cite{li2017blind}, and the code is then recovered through searches whose complexity grows exponentially with $n$~\cite{cluzeau2008code}, \cite{li2017blind}, \cite{dai2021blind}. In contrast, this work examines not merely whether the rank drops, but where it drops. By successively widening the observation matrix with the hypothesized block-length row stride, we obtain a rank-increment sequence whose positions reveal the code parameters and its information set. The main contributions are 

\begin{itemize}

\item \textit{Codebook-independent identification:} Soft-information-based recognizers~\cite{moosavi2014fast}, code-membership tests~\cite{chabot2007recognition}, and learning-based classifiers~\cite{ma2026dualbranch}, \cite{liu2026blind}--\cite{zhu2026ctn} select the transmitted code from a predefined codebook-pool and cannot identify a code outside it. The proposed method assumes only the field $\mathbb{F}_q$ and an upper bound on the block length, $n_{\rm max}$ and applies to any of the $q^{k(n-k)}$ systematic codes of each admissible $(n,k)$.

\item \textit{A rank-increment signature for $n$, $k$, and $\tau_0$:} We prove (Theorem~1) that, under the correct hypothesis, the rank increments follow the periodic signature $(1^k0^{n-k})^\infty$. This signature distinguishes the true block length from its multiples and directly identifies $n$, $k$, and, in general, $\tau_0$, without requiring normalized-rank minimization \cite{barbier2009forward}, GCD post-processing \cite{li2017blind}, or decision thresholds.

\item \textit{A finite-observation guarantee:} Accounting for the overlap between consecutive rows of the information-sequence matrix, we derive a closed-form bound on the number of rows required to achieve confidence $1-\epsilon$ (Theorem~2), rather than relying on random-matrix assumptions~\cite{barbier2009forward}. In the noiseless case, the required number of codewords scales as $2k+\log_q(1/\epsilon)$, approaching twice the information-theoretic minimum~\cite{cluzeau2008code}.

\item \textit{Polynomial-time reconstruction with built-in validation:} The information set revealed by the rank-increment signature enables
recovery of the parity submatrix by solving a linear system over
$\mathbb{F}_q$, avoiding exhaustive dual-vector search~\cite{li2017blind}
and association-rule mining~\cite{dai2021blind}. The remaining observations validate each candidate through a normalized reconstruction error that resolves competing hypotheses without knowledge of channel statistics. The conservative complexity is polynomial in the observation length $L$ and  $n_{\max}$, whereas the algorithms in \cite{li2017blind} and \cite{dai2021blind} scale exponentially with $n$.

\item \textit{Noisy multi-antenna reception.} We extend blind linear block code identification to asynchronous
reception over $q$-ary symmetric channels with multiple receive
antennas and derive the exact correct-detection probability of
symbol-wise plurality combining, explicitly accounting for ties.

\end{itemize}

\subsection{Paper Organization}
The remainder of this paper is organized as follows. Section II introduces the system model and formulates the blind identification problem. Section III develops the rank-increment signature and presents the synchronous and asynchronous identification procedures, including generator-matrix reconstruction and ambiguity resolution. Section IV extends the asynchronous identification framework to noisy channels with multiple receive antennas, introduces the symbol-wise plurality-combining strategy, and analyzes the computational complexity. Section V presents the simulation results, and Section VI concludes the paper.

\section{System Model} \label{sec:system_model}

Consider a noiseless communication system employing an unknown systematic linear block code over the finite field $\mathbb{F}_q$. The encoder maps an information vector $\mathbf{u}_j\in\mathbb{F}_q^k$ to a codeword $\mathbf{c}_j=\mathbf{u}_j\mathbf{G}$, where $\mathbf{G}\in\mathbb{F}_q^{k\times n}$ is a full-row-rank systematic generator matrix of the form
\begin{equation}
\label{eq_generator}
\mathbf{G}=[\mathbf{I}_k\mid\mathbf{P}],
\end{equation}
where $\mathbf{I}_k$ is the $k\times k$ identity matrix and $\mathbf{P}\in\mathbb{F}_q^{k\times(n-k)}$. The block length $n$, code dimension $k$, and matrix $\mathbf{P}$ are unknown to the receiver.
The receiver observes a sequence of $L$ consecutive coded symbols,
\begin{equation}
\label{eq_sync}
\mathbf{y}=(y_1,y_2,\ldots,y_L),
\end{equation}
without prior knowledge of the coding parameters or generator matrix. In the synchronous setting, the observation sequence is assumed to be aligned with the codeword boundaries. The asynchronous case, in which the receiver does not know the alignment, is also studied in this work.

The unknown block length is assumed to satisfy
\begin{equation}
2\leq n\leq n_{\max},
\end{equation}
where $n_{\max}$ is a known upper bound. The code dimension satisfies $1\leq k<n$. Accordingly, the admissible set of code-parameter pairs is
\begin{equation}
\label{eq_parameter_space}
\mathcal{P}
=
\left\{
(n,k):
2\leq n\leq n_{\max},\;
1\leq k<n
\right\}.
\end{equation}
For each admissible pair $(n,k)$, define the set of systematic generator matrices as
\begin{equation}
\label{eq_generator_set}
\mathcal{G}_{n,k}
=
\left\{
[\mathbf{I}_k\mid\mathbf{P}]:
\mathbf{P}\in\mathbb{F}_q^{k\times(n-k)}
\right\}.
\end{equation}
Thus, the unknown coding system is characterized by the tuple $(n,k,\mathbf{G})$, where $(n,k)\in\mathcal{P}$ and $\mathbf{G}\in\mathcal{G}_{n,k}$.

The objective is to identify the unknown systematic linear block code directly from the received observations, without requiring a predefined finite pool of complete candidate codes. The identification procedure consists of two stages:

\noindent\textbf{Stage I: Code-parameter identification.}
The block length $n$ and dimension $k$ are inferred from structural properties of the observation sequence, specifically the rank increments of appropriately constructed observation matrices.

 \noindent\textbf{Stage II: Generator-matrix reconstruction and ambiguity resolution.}
For each candidate pair $(n,k)$ identified in Stage I, a systematic generator matrix $\mathbf{G}=[\mathbf{I}_k\mid\mathbf{P}]$ is reconstructed from the corresponding observed codeword segments. Since different generator matrices can produce identical finite rank-increment signatures for the same $(n,k)$, the reconstructed candidates are further evaluated based on their consistency with the observed codewords. The candidate generator matrix that achieves the highest consistency is selected as the final estimate.

\section{Synchronous Noiseless Identification} \label{sec:noiseless}

We first consider the synchronous, noiseless setting, where the observed sequence is aligned with a codeword boundary. The unknown code parameters are identified by exploiting the rank properties of observation matrices constructed for candidate block lengths.

\subsection{Rank-Increment Signature-Based Identification}
\label{subsec:rank_representation}

For each hypothesized block length $n$, we construct an observation matrix whose rows consist of consecutive segments of the received sequence, with successive segments separated by $n$ symbols. Specifically, for a positive integer $J$ and a segment length $\ell$,
define
\begin{equation}
\label{eq:observation_matrix}
\mathbf{R}_n^{(J)}(\ell)
\triangleq
\begin{bmatrix}
y_1 & y_2 & \cdots & y_\ell\\
y_{n+1} & y_{n+2} & \cdots & y_{n+\ell}\\
y_{2n+1} & y_{2n+2} & \cdots & y_{2n+\ell}\\
\vdots & \vdots & & \vdots\\
y_{(J-1)n+1} & y_{(J-1)n+2} & \cdots & y_{(J-1)n+\ell}
\end{bmatrix}
\in\mathbb{F}_q^{J\times\ell},
\end{equation}
provided that $(J-1)n+\ell\leq L$. The rank associated with the hypothesized block length is
\begin{equation}
\label{eq:observation_rank}
\rho_n(\ell)
\triangleq
\operatorname{rank}_{\mathbb{F}_q}
\bigl(\mathbf{R}_n^{(J)}(\ell)\bigr),
\end{equation}
where $\rho_n(0) \triangleq 0$. The rank increment is defined as
\begin{equation}
\label{eq:rank_increment}
\Delta\rho_n(\ell)
\triangleq
\rho_n(\ell)-\rho_n(\ell-1),
\qquad \ell\geq 1.
\end{equation}

The proposed identification method exploits the evolution of $\rho_n(\ell)$ as $\ell$ increases. For the correct block length, the rank increments exhibit a structured pattern under suitable rank-richness conditions. This pattern is subsequently used to identify the code parameters.

\begin{theorem}
\label{thm:rank_signature}
Consider a synchronous, noiseless communication system employing an
unknown systematic linear block code over $\mathbb{F}_q$, with generator
matrix
\[
\mathbf{G}=[\mathbf{I}_k\mid\mathbf{P}],
\]
where $1\leq k<n$. Let $\mathbf{u}_j\in\mathbb{F}_q^k$ denote the
information vector associated with the $j$th codeword. For a candidate
block length equal to the true block length $n$, define
\begin{align}
\ell=\alpha n+r,
\qquad
\alpha\in\mathbb{N}_0,\quad 0\leq r<n,
\end{align}
and the information-sequence matrix
\begin{align}\label{information_matrix}
\mathbf{U}_{\alpha}^{(J)}
=
\begin{bmatrix}
\mathbf{u}_1 & \mathbf{u}_2 & \cdots & \mathbf{u}_{\alpha+1}\\
\mathbf{u}_2 & \mathbf{u}_3 & \cdots & \mathbf{u}_{\alpha+2}\\
\vdots & \vdots & \ddots & \vdots\\
\mathbf{u}_J & \mathbf{u}_{J+1} & \cdots & \mathbf{u}_{J+\alpha}
\end{bmatrix}
\in\mathbb{F}_q^{J\times(\alpha+1)k},
\end{align}
where each block entry $\mathbf{u}_j$ contributes $k$ columns to the
matrix. If the rank-richness condition
\begin{align}\label{richness_condition}
\operatorname{rank}_{\mathbb{F}_q}\!\left(\mathbf{U}_{\alpha}^{(J)}\right)
=(\alpha+1)k
\end{align}
holds, then the rank of the corresponding codeword-boundary observation
matrix in \eqref{eq:observation_matrix} satisfies
\begin{align}\label{rank_formula}
\rho_n(\ell)=\alpha k+\min\{r,k\}.
\end{align}
Consequently, the rank increments exhibit the following periodic pattern:
\begin{align}
\label{rank_richness}
\Delta\rho_n(\ell)=
\begin{cases}
1, & 0\leq(\ell-1)\bmod n<k,\\
0, & k\leq(\ell-1)\bmod n<n,
\end{cases}
\end{align}
where \(\bmod\) denotes the modulo operation. Hence, under the stated rank-richness condition, the rank-increment
sequence exhibits the following periodic pattern
\begin{align}
\underbrace{1,\ldots,1}_{k},
\underbrace{0,\ldots,0}_{n-k},
\underbrace{1,\ldots,1}_{k},
\underbrace{0,\ldots,0}_{n-k},
\ldots
\end{align}
whose fundamental period is $n$ and whose initial run of ones has
length $k$.
\end{theorem}

\begin{proof}
The proof is provided in Appendix~\ref{app:proof-theorem1}.
\end{proof}

The rank-increment signature derived in Theorem~\ref{thm:rank_signature}
can be used to identify the unknown block length and dimension of a
systematic linear block code. Under the noiseless and synchronous
observation model, suppose that the rank-richness condition holds for
 $\alpha=0$ for $\ell=1,\ldots,n$ and for  $\alpha=1$ at
$\ell=n+1$. Then, the rank-increment signature associated with the
true block length $n$, evaluated over $\ell=1,\ldots,n+1$, is
\begin{equation}
\label{eq:true_rank_increment_signature}
\boldsymbol{\delta}_{n}
=
(
\underbrace{1,\ldots,1}_{k},
\underbrace{0,\ldots,0}_{n-k},
1
).
\end{equation}
For each candidate block length $n'\in\{2,\ldots,n_{\max}\}$,
let
\begin{equation}
\boldsymbol{\delta}_{n'}
=
\big(
\Delta\rho_{n'}(1),
\Delta\rho_{n'}(2),
\ldots,
\Delta\rho_{n'}(n'+1)
\big)
\end{equation}
denote the corresponding finite rank-increment signature computed
from $\mathbf{R}_{n'}^{(J)}(\ell)$. Define the set of candidate block
lengths whose signatures match the expected pattern as
\begin{align}
\mathcal{C}_{\mathrm{Sync}}
=
\bigg\{
&n'\in\{2,\ldots,n_{\max}\}
\ \big|\ 
\exists\, k'\in\{1,\ldots,n'-1\}
,
\nonumber\\[-1mm]
&
\boldsymbol{\delta}_{n'}
=
(
\underbrace{1,\ldots,1}_{k'},
\underbrace{0,\ldots,0}_{n'-k'},
1
)
\bigg\}.
\label{eq:candidate_block_length_set}
\end{align}
Whenever the stated rank-richness conditions hold for the true
parameters, the true block length satisfies $n\in\mathcal{N}$.
If $\mathcal{N}=\{n\}$, the block length is uniquely identified by
the observed finite signature. Once $n$ is identified, the dimension
$k$ is obtained as the number of leading ones in
$\boldsymbol{\delta}_{n}$.

\subsection{Finite-Observation Analysis of Rank-Increment Signatures}
\label{subsec:signature_identification}

In practice, only a finite observation sequence is available. Theorem~\ref{theorem_rich} establishes a sufficient number of rows $J$ to ensure that the rank-richness condition holds for a specified value of $\alpha$ with probability at least $(1-\epsilon)$, assuming that the transmitted information vectors are \ac{iid}. This guarantee ensures that the corresponding rank formula holds with the stated probability. However, it does not, by itself, guarantee that no incorrect candidate block length yields the same finite rank-increment signature.

\begin{theorem}[A sufficient finite-$J$ rank-richness condition]
\label{theorem_rich}
Let
\[
\mathbf{u}_1,\mathbf{u}_2,\ldots
\overset{\mathrm{i.i.d.}}{\sim}
\operatorname{Unif}(\mathbb{F}_q^k),
\]
and define $d=(\alpha+1)k$. For any $0<\epsilon<1$, the rank-richness
condition
\[
\operatorname{rank}\big(\mathbf{U}_{\alpha}^{(J)}\big)=d
\]
holds with probability at least $1-\epsilon$ whenever
\begin{equation}
\label{eq:finite_J_richness_condition}
J\geq
J_{\mathrm{suff}}(\alpha,k,q,\epsilon)
\triangleq
\max\left\{
d,\,
\left\lceil
\log_q\left(\frac{q^d-1}{\epsilon}\right)
\right\rceil
\right\}, 
\end{equation}
where $\lceil \cdot \rceil$ denotes the ceiling operator.
\end{theorem}

\begin{proof}
The proof is provided in Appendix~\ref{appendix b}.
\end{proof}

To determine a sufficient observation length for identifying a code of block length $n$ from one period of the rank-increment signature, we consider the worst-case dimension $k=n-1$ and define
\begin{subequations}
\label{eq:async_richness_thresholds}
\begin{align}
J_0^{(n)}
&\triangleq J_{\mathrm{suff}}(0,n-1,q,\epsilon),
\label{eq:async_richness_thresholds_a}\\
J_1^{(n)}
&\triangleq J_{\mathrm{suff}}(1,n-1,q,\epsilon).
\label{eq:async_richness_thresholds_b}
\end{align}
\end{subequations}
For $\alpha=0$ and $\ell=1,\ldots,n$, and for $\alpha=1$ and $\ell=n+1$, the rank-richness condition requires $J\geq J_0^{(n)}$ and $J\geq J_1^{(n)}$, respectively. Thus,
\begin{equation}\label{equality}
J(n,\ell) \geq
\begin{cases}
J_0^{(n)}, & \ell=1,\ldots,n,\\[2mm]
J_1^{(n)}, & \ell=n+1.
\end{cases}
\end{equation}
Since the observation matrix in \eqref{eq:observation_matrix} is valid only if $(J-1)n+\ell\leq L$, the required observation length is
\begin{equation}
\label{eq:sync_observation_length}
L^{\rm Sync}(n,\ell) \geq
\begin{cases}
(J_0^{(n)}-1)n+\ell, & \ell=1,\ldots,n,\\[2mm]
(J_1^{(n)}-1)n+\ell, & \ell=n+1.
\end{cases}
\end{equation}
Because $J_1^{(n)}>J_0^{(n)}$, the final rank increment at $\ell=n+1$ imposes the most stringent requirement. In particular, if
$L<J_1^{(n)}n+1$, the observation sequence $\mathbf y$ is insufficient to construct the corresponding matrix under the rank-richness condition. Consequently, the complete rank-increment signature cannot be evaluated with confidence level $1-\epsilon$.

For a given observation sequence $\mathbf{y}$ of length $L$, all
admissible candidate block lengths $n'\in\{2,\cdots, n_{\max}\}$ can be
examined only if the observation-length constraint is satisfied for
each candidate. Hence, we have 
\begin{align}
\label{eq:observation_length_constraint}
L & \geq \max_{2\leq n'\leq n_{\max}} \left\{L^{\rm Sync}(n',n'+1)\right\}
\\ \nonumber 
&=\max_{2\leq n' \leq n_{\max}}
\left\{J_1^{(n')}n'+1\right\}.
\end{align}

\begin{algorithm}[!t]
\fontsize{10pt}{11pt}\selectfont
\caption{Blind Identification of Systematic Linear Block Codes
under Asynchronous Observation}
\label{alg:async_identification}
\begin{algorithmic}[1]
\Require Sequence $\mathbf y$ of length $L$ over
$\mathbb F_q$, $n_{\min}=2$, $n_{\max}$, and signature confidence level $(1-\epsilon)$
\Ensure $(\hat n,\hat k,\hat\tau)$ or
an identification status message

\State Compute $J_1^{(n')}$ for each
$n'=2,\ldots,n_{\max}$ using
\eqref{eq:async_richness_thresholds_b}
\State Define the feasible candidate-length set
\[
\mathcal N_L=
\left\{n'\in\{2,\ldots,n_{\max}\}:
(J_1^{(n')}+1)n'\le L\right\}.
\]
\If{$\mathcal N_L=\emptyset$}
    \State \Return {``Insufficient observations"}
\EndIf
\State Initialize $\mathcal{C}_{\mathrm{rank}}\gets\emptyset$.

\ForAll{$n'\in\mathcal N_L$}
\State Compute $J_0^{(n')}$ using \eqref{eq:async_richness_thresholds_a}
    \For{$\tau'=0,\ldots,n'-1$}
        \State $\rho_{n',\tau'}(0)\gets0$, $k'\gets0$,
        ${zeroSeen}\gets{false}$,
        ${match}\gets{true}$.
        \For{$\ell=1,\ldots,n'$}
            \State Compute
            $
            \rho_{n',\tau'}(\ell)=
            \operatorname{rank}
            \bigl(\mathbf R_{n',\tau'}^{(J_0^{(n')})}(\ell)\bigr).
            $
            \State $\Delta\rho_{n',\tau'}(\ell)\gets\rho_{n',\tau'}(\ell)-\rho_{n',\tau'}(\ell-1)$.
            \If{$\Delta\rho_{n',\tau'}(\ell)\notin\{0,1\}$}
                \State ${match}\gets{false}$.
                \State \textbf{break}
            \ElsIf{$\ell=1$ \textbf{and} $\Delta\rho_{n',\tau'}(\ell)=0$}
                \State ${match}\gets{false}$.
                \State \textbf{break}
            \ElsIf{$\Delta\rho_{n',\tau'}(\ell)=1$}
                \If{${zeroSeen}={true}$}
                    \State ${match}\gets{false}$.
                    \State \textbf{break}
                \EndIf
                \State $k'\gets k'+1$.
            \Else
                \State ${zeroSeen}\gets{true}$.
            \EndIf
            \State $\rho_{n',\tau'}(\ell-1)\gets\rho_{n',\tau'}(\ell)$.
        \EndFor

        \If{${match}={false}$ \textbf{or}
        $k'=n'$}
            \State \textbf{continue}
        \EndIf

        \State Compute
        $
        \rho_{n',\tau'}^{(J_1^{(n')})}(n')
        =\operatorname{rank}
        \bigl(\mathbf R_{n',\tau'}^{(J_1^{(n')})}(n')\bigr).
        $
        \[
        \rho_{n',\tau'}^{(J_1^{(n')})}(n'+1)
        =\operatorname{rank}
        \bigl(\mathbf R_{n',\tau'}^{(J_1^{(n')})}(n'+1)\bigr).
        \]
        \State $\Delta\rho_{n',\tau'}(n'+1)\gets
        \rho_{n',\tau'}^{(J_1^{(n')})}(n'+1)
        -\rho_{n',\tau'}^{(J_1^{(n')})}(n')$.

        \If{$\Delta\rho_{n',\tau'}(n'+1)=1$}
            \State $\mathcal \mathcal{C}_{\mathrm{rank}}\gets
            \mathcal \mathcal{C}_{\mathrm{rank}}\cup\{(n',k',\tau')\}$.
        \EndIf
    \EndFor
\EndFor

\If{$|\mathcal{C}_{\mathrm{rank}}|=1$}
    \State \Return the unique element of $\mathcal C_{\mathrm{rank}}$
\ElsIf{$|\mathcal{C}_{\mathrm{rank}}|=0$}
    \State \Return {``No matching candidate"}
\Else
    \State \Return {``Non-unique identification"} and $\mathcal{C}_{\mathrm{rank}}$
\EndIf
\end{algorithmic}
\end{algorithm}

\subsection{Asynchronous Observation}
\label{subsec:asynchronous}

In the asynchronous setting, the receiver does not know the
alignment of the received sequence with the transmitted codewords.
Let $\tau_0 \in \{0,1,\ldots,n-1\}$ denote the unknown offset, where
$\tau_0$ received symbols precede the first complete aligned codeword.
The receiver observes
$\mathbf{y}=(y_1,y_2,\ldots,y_L)$ and seeks to identify the
unknown code parameters $(n,k)$ and the offset $\tau_0$.

For a candidate block length
$n'\in\{2,\ldots,n_{\max}\}$ and a candidate offset
$\tau'\in\{0,1,\ldots,n'-1\}$, define the observation matrix
\begin{equation}
\label{eq:async_observation_matrix}
\mathbf{R}_{n',\tau'}^{(J)}(\ell)
\triangleq
\begin{bmatrix}
y_{\tau'+1} & \cdots & y_{\tau'+\ell}\\
y_{\tau'+n'+1} & \cdots & y_{\tau'+n'+\ell}\\
\vdots & & \vdots\\
y_{\tau'+(J-1)n'+1} & \cdots &
y_{\tau'+(J-1)n'+\ell}
\end{bmatrix},
\end{equation}
provided that
\begin{equation}
\label{eq:async_matrix_validity}
\tau'+(J-1)n'+\ell\le L.
\end{equation}
The corresponding rank and rank increment are defined as
\begin{align}
\rho_{n',\tau'}(\ell)
& \triangleq
\operatorname{rank}_{\mathbb{F}_q}
\left(\mathbf{R}_{n',\tau'}^{(J)}(\ell)\right),
\label{eq:async_rank}\\
\Delta\rho_{n',\tau'}(\ell)
& \triangleq
\rho_{n',\tau'}(\ell)
-\rho_{n',\tau'}(\ell-1),
\qquad \ell\ge 1,
\label{eq:async_rank_increment}
\end{align}
where $\rho_{n',\tau'}(0)\triangleq  0$.

For the true block length and offset, $(n',\tau')=(n,\tau_0)$,
the observation matrix is aligned with the transmitted codeword
boundaries. Under the rank-richness conditions of
Theorem~\ref{thm:rank_signature}, the associated rank-increment
signature over $\ell=1,\ldots,n+1$ follows the pattern
\begin{equation}
\label{eq:async_true_signature}
\boldsymbol{\delta}_{n,\tau_0}
=
(
\underbrace{1,\ldots,1}_{k},
\underbrace{0,\ldots,0}_{n-k},
1
). 
\end{equation}
This characterization applies to the true block length and
alignment. It does not imply that an arbitrary incorrect candidate
$(n',\tau')$ must produce a different signature.
Accordingly, the receiver evaluates the rank-increment signature
for each admissible candidate pair $(n',\tau')$ and each
candidate dimension $k'\in\{1,\ldots,n'-1\}$. We define
\begin{align}
\mathcal{C}_{\mathrm{Async}}
& =
\bigg\{
(n',k',\tau'):\;
2\le n'\le n_{\max},\
1\le k'<n',\
\nonumber\\[-1mm]
&
0\le\tau'<n',
\boldsymbol{\delta}_{n',\tau'}
=
(
\underbrace{1,\ldots,1}_{k'},
\underbrace{0,\ldots,0}_{n'-k'},
1
)
\bigg\},
\label{eq:async_candidate_set}
\end{align}
where the signature for any candidate pair $(n',\tau')$ is defined as
\begin{equation}
\label{eq:async_signature_definition}
\boldsymbol{\delta}_{n',\tau'}
\triangleq
\big(
\Delta\rho_{n',\tau'}(1),\ldots,
\Delta\rho_{n',\tau'}(n'+1)
\big).
\end{equation}
It is worth mentioning, only candidates for which all required observation matrices are
available are tested.

Following the same approach as in the synchronous setting, we derive a sufficient observation length for asynchronous identification. Let $J_0^{(n)}$ and $J_1^{(n)}$ denote the row counts required by the rank-richness conditions for evaluating the true-pair signature over $\ell=1,\ldots,n$ and at $\ell=n+1$, respectively. For a given offset $\tau$, the observation length must satisfy
\begin{equation}
\label{eq:async_length_known_offset}
L^{\rm Async}(n,\ell,\tau) \ge
\begin{cases}
(J_0^{(n)}-1)n+\ell+\tau,
& 1\le\ell\le n,\\
(J_1^{(n)}-1)n+\ell+\tau,
& \ell=n+1.
\end{cases}
\end{equation}
Since the offset is unknown, we consider the worst-case value $\tau=n-1$, yielding
\begin{equation}
\label{eq:async_length_unknown_offset}
L^{\rm Async}(n,\ell) \ge
\begin{cases}
J_0^{(n)}n+\ell-1,
& 1\le\ell\le n,\\
J_1^{(n)}n+\ell-1,
& \ell=n+1.
\end{cases}
\end{equation}
As $J_1^{(n)}>J_0^{(n)}$, a sufficient observation length for evaluating the complete true-pair signature at every possible offset is therefore
\begin{equation}
\label{eq:async_length_true_pair}
L^{\rm Async}(n)\ge (J_1^{(n)}+1)n.
\end{equation}
Finally, since the receiver tests all candidate block lengths $n'\in\{2,\ldots,n_{\max}\}$ and their corresponding offsets, the observation sequence must be sufficiently long to construct every required candidate observation matrix. Thus, the overall sufficient observation length is
\begin{equation}
\label{eq:async_length_all_candidates}
L \ge
\max_{n'\in\{2,\ldots,n_{\max}\}}
\left\{(J_1^{(n')}+1)n'\right\}.
\end{equation}

Under the rank-richness conditions and with a sufficient number of observations, the true parameter triple $(n,k,\tau_0)$ belongs to $\mathcal{C}_{\mathrm{Async}}$. Unique identification is achieved if and only if $\mathcal{C}_{\mathrm{Async}}$ contains exactly one triple. However, the rank-increment signature associated with the true parameter triple does not, by itself, guarantee that $\mathcal{C}_{\mathrm{Async}}=\{(n,k,\tau_0)\}$, since an incorrect candidate triple may produce the same finite signature. Excluding such false candidates therefore requires an additional validation step, which is developed in Subsection~\ref{subsec:ambiguity_resolution}.
The resulting identification procedure
is summarized in Algorithm~\ref{alg:async_identification}.

\begin{algorithm}[t]
\caption{Generator Matrix Reconstruction and Ambiguity Resolution}
\label{alg:ambiguity_resolution}
\begin{algorithmic}[1]
\fontsize{10pt}{11pt}\selectfont

\Require Observed sequence $\mathbf{y}$, candidate set
$\mathcal{C}_{\mathrm{rank}}$
\Ensure Final candidate set $\mathcal{C}_{\mathrm{final}}$ and
reconstructed generator matrix $\widehat{\mathbf{G}}$, if unique

\State $\mathcal{C}_{\mathrm{valid}}\gets\emptyset$
\State $\mathcal{C}_{\mathrm{final}}\gets\emptyset$

\For{each $\theta=(n',k',\tau')\in\mathcal{C}_{\mathrm{rank}}$}

    \State Compute
    $J'=\left\lfloor\frac{L-\tau'}{n'}\right\rfloor$

    \If{$J'\leq k'$}
        \State \textbf{continue}
    \EndIf

    \State Construct
    $\widehat{\mathbf{R}}_{n',\tau'}^{(J')}$
    from $y_{\tau'+1},y_{\tau'+2},\ldots,y_L$

    \State Partition
    $\widehat{\mathbf{R}}_{n',\tau'}^{(J')}
    =
    [\mathbf{A}_{\theta}\mid\mathbf{B}_{\theta}]$

    \If{$\operatorname{rank}(\mathbf{A}_{\theta})<k'$}
        \State \textbf{continue}
    \EndIf

    \State Select $k'$ linearly independent rows of
    $\mathbf{A}_{\theta}$ and denote their index set by
    $\mathcal{I}_0$

    \State Compute
    $\widehat{\mathbf{P}}_{\theta}
    \gets
    \mathbf{A}_{\theta}(\mathcal{I}_0,:)^{-1}
    \mathbf{B}_{\theta}(\mathcal{I}_0,:)$

    \State Construct
    $\widehat{\mathbf{G}}_{\theta}
    \gets
    [\mathbf{I}_{k'}\mid\widehat{\mathbf{P}}_{\theta}]$

    \State Define the validation index set
    $\mathcal{I}_{\mathrm{v}}
    \gets
    \{1,\ldots,J'\}\setminus\mathcal{I}_0$

    \State Compute the validation residual
    \\
    $\mathbf{E}_{\theta}
    \gets
    \mathbf{B}_{\theta}(\mathcal{I}_{\mathrm{v}},:)
    -
    \mathbf{A}_{\theta}(\mathcal{I}_{\mathrm{v}},:)
    \widehat{\mathbf{P}}_{\theta}$

    \State Compute the normalized reconstruction error
    \[
    e(\theta)\gets
    \frac{\|\mathbf{E}_{\theta}\|_0}
    {(J'-k')(n'-k')}
    \]

    \State Add $\theta$ to $\mathcal{C}_{\mathrm{valid}}$
    \State Store $\widehat{\mathbf{G}}_{\theta}$ and $e(\theta)$

\EndFor

\If{$\mathcal{C}_{\mathrm{valid}}=\emptyset$}

    \State \Return ``No valid candidate''

\Else

    \State Compute the minimum reconstruction error
    \[
    e_{\min}\gets
    \min_{\theta\in\mathcal{C}_{\mathrm{valid}}}e(\theta)
    \]

    \State Construct the minimum-error candidate set
    \[
    \mathcal{C}_{\min}\gets
    \left\{
    \theta\in\mathcal{C}_{\mathrm{valid}}:
    e(\theta)=e_{\min}
    \right\}
    \]

    \If{$|\mathcal{C}_{\min}|=1$}

        \State $\mathcal{C}_{\mathrm{final}}\gets\mathcal{C}_{\min}$
        \State Let $\hat{\theta}$ denote its unique element
        \State Retrieve $\widehat{\mathbf{G}}_{\hat{\theta}}$

        \State \Return $\hat{\theta}=(\hat n,\hat k,\hat\tau)$
        and $\widehat{\mathbf{G}}_{\hat{\theta}}$

    \Else

        \State $\mathcal{C}_{\mathrm{final}}\gets\mathcal{C}_{\min}$
        \State \Return ``Ambiguous identification''

    \EndIf

\EndIf
\end{algorithmic}
\end{algorithm}

\subsection{Generator Matrix Reconstruction and Ambiguity Resolution}
\label{subsec:ambiguity_resolution}

The rank-based identification procedure may yield more than one candidate parameter triples, particularly when only a limited, small, number of observations is available. Furthermore, in the presence of channel errors or noise, the rank-based criterion alone may not be sufficient to uniquely identify the underlying code parameters. To address these issues, we employ a candidate-wise generator matrix reconstruction and validation procedure. Specifically, for each candidate, the generator matrix is reconstructed using a subset of the available observations and subsequently evaluated using independent validation observations. The resulting reconstruction error provides a means of discriminating among candidate parameter triples in both noiseless and noisy scenarios.

Let
$\mathcal{C}_{\mathrm{rank}}
=
\left\{
(n_1,k_1,\tau_1), (n_2,k_2,\tau_2), \cdots , (n_N,k_N,\tau_N)
\right\}
$
denote the set of candidate parameter triples obtained from the
rank-based identification stage. For each candidate
$\theta=(n',k',\tau')\in\mathcal{C}_{\mathrm{rank}}$, the
corresponding observation matrix is constructed and partitioned as
\begin{equation}
\widehat{\mathbf R}_{n',\tau'}^{(J')}
=
[
\mathbf A_{\theta}
\mid
\mathbf B_{\theta}
],
\end{equation}
where $\mathbf A_{\theta}\in\mathbb F_q^{J'\times k'}$ and
$\mathbf B_{\theta}\in\mathbb F_q^{J'\times(n'-k')}$, with
$J'=\left\lfloor\frac{L-\tau'}{n'}\right\rfloor$,
where $\lfloor\cdot\rfloor$ denotes the floor operator.

A candidate is considered reconstructible if
$\operatorname{rank}(\mathbf A_{\theta})=k'$.
For each reconstructible candidate, the corresponding parity
submatrix $\widehat{\mathbf P}_{\theta}$ is estimated using
$k'$ linearly independent rows of $\mathbf A_{\theta}$ to solve
\begin{equation}\label{inverse}
\mathbf A_{\theta}\widehat{\mathbf P}_{\theta}
=
\mathbf B_{\theta}.
\end{equation}
Let $\mathcal I_0$ denote the indices of these selected rows.
The candidate generator matrix is then given by
\begin{equation}
\widehat{\mathbf G}_{\theta}
=
[
\mathbf I_{k'}
\mid
\widehat{\mathbf P}_{\theta}
].
\end{equation}

To evaluate the consistency of each reconstructed generator matrix
with the observations not used for reconstruction, we define the
validation index set as
\begin{equation}
\mathcal I_{\mathrm v}
=
\{1,\ldots,J'\}\setminus\mathcal I_0.
\end{equation}
The corresponding validation residual is
\begin{equation}
\mathbf E_{\theta}
=
\mathbf B_{\theta}(\mathcal I_{\mathrm v},:)
-
\mathbf A_{\theta}(\mathcal I_{\mathrm v},:)
\widehat{\mathbf P}_{\theta}.
\end{equation}
The normalized reconstruction error is defined as
\begin{equation}
e(\theta)
=
\frac{
\left\|\mathbf E_{\theta}\right\|_0
}{
(J'-k')(n'-k')
},
\label{eq:normalized_reconstruction_error}
\end{equation}
where \(\|\cdot\|_0\) denotes the number of nonzero entries in a matrix. The denominator $(J'-k')(n'-k')$ is the total number of parity-symbol
equations in the validation set, which contains $J'-k'$ rows and
$n'-k'$ parity symbols per row. Accordingly, \(e(\theta)\) represents the fraction of parity-symbol equations that are not satisfied by the reconstructed generator matrix over the validation observations. In the noiseless case, the correct candidate is expected to yield zero reconstruction error. However, incorrect candidates may also yield zero error when the available observations are insufficient to distinguish them. In the presence of channel errors or noise, the reconstruction error may be nonzero even for the correct candidate. In this case, the minimum-error criterion selects the candidate that achieves the best consistency with the available validation observations.

In the presence of channel errors, the reconstructed parity submatrix \(\widehat {\bf P}_\theta\) may be sensitive to the choice of the index set \(\mathcal I_0\) used in \eqref{inverse}. Errors in the selected observations can lead to an inaccurate reconstruction, even when the candidate parameters are correct. Although the validation error \(e(\theta)\) assesses consistency with the remaining observations, it does not eliminate this sensitivity. A possible robustness enhancement is to repeat the reconstruction using multiple randomly selected sets of \(k'\) linearly independent rows and retain the reconstruction with the smallest validation error. This \ac{ransac}-style strategy may improve robustness to channel errors at the cost of additional computation and is left for future investigation.

Let $\mathcal C_{\mathrm{valid}}$ denote the subset of
$\mathcal C_{\mathrm{rank}}$ containing candidates for which
generator-matrix reconstruction and subsequent validation are
feasible. Specifically, we require $J'>k'$, ensuring that at
least one observation row remains for validation after selecting
$k'$ linearly independent rows for generator-matrix reconstruction.
When $\mathcal C_{\mathrm{valid}}\neq\emptyset$, the
minimum-error candidate set is defined as
\begin{equation}
\mathcal C_{\min}
=
\underset{\theta\in\mathcal C_{\mathrm{valid}}}{\arg\min}
\;e(\theta).
\label{eq:minimum_error_candidate_set}
\end{equation}
The final identification decision is then given by
\begin{equation}
\widehat{\theta}
=
\begin{cases}
\theta^\star,
&
\mathcal C_{\min}=\{\theta^\star\},\\[1mm]
\text{ambiguous},
&
|\mathcal C_{\min}|>1,\\[1mm]
\text{no valid candidate},
&
\mathcal C_{\mathrm{valid}}=\emptyset.
\end{cases}
\label{eq:ambiguity_resolution_decision}
\end{equation}
The resulting procedure is summarized in
Algorithm~\ref{alg:ambiguity_resolution}.

\section{Asynchronous Blind Identification under Noisy Multi-Antenna Reception} \label{sec:async_mimo}

Rank-based blind identification of linear block codes relies on the
algebraic structure of the observation matrices and is therefore
sensitive to channel errors, which may distort rank increments and
lead to incorrect parameter estimates. In addition to the errors affecting rank-increment signatures, residual channel errors may also affect generator-matrix reconstruction. 
To improve identification
reliability, we consider a cognitive receiver equipped with multiple
antennas that obtains independent noisy observations of the same
coded sequence. By exploiting spatial diversity, the receiver can
mitigate the effects of channel errors and improve the reliability
of code identification. Residual channel errors may also affect generator-matrix reconstruction, which depends on the selected set of linearly independent observations. The repeated-subset reconstruction strategy discussed in Section III-D provides a potential complementary enhancement to diversity combining, particularly when residual errors remain after multi-antenna combining.

Rank-based blind identification of linear block codes relies on the algebraic structure of the observation matrices and is therefore sensitive to noise, which may distort rank increments and lead to incorrect parameter estimates. In addition to affecting rank-increment signatures, residual channel errors may compromise generator-matrix reconstruction, which depends on the selected set of linearly independent observations. To improve identification reliability, we consider a cognitive receiver equipped with multiple antennas that obtains independent noisy observations of the same coded sequence. By exploiting spatial diversity, the receiver can mitigate the effects of channel errors and improve the reliability of code identification. The repeated-subset reconstruction strategy discussed in Section III-D provides a potential complementary enhancement to diversity combining, particularly when residual errors remain after multi-antenna combining.

The received symbol at antenna $a$ is modeled as
\begin{align}
y_i^{(a)}
=
c_i+e_i^{(a)},
\qquad i=1,\ldots,L,\quad a=1,\ldots,A,
\end{align}
where $c_i\in\mathbb{F}_q$ denotes the transmitted coded symbol,
$e_i^{(a)}\in\mathbb{F}_q$ represents the channel error at antenna
$a$, and addition is performed over $\mathbb{F}_q$. We assume
independent $q$-ary symmetric channels (QSCs) across the receive
antennas, each with symbol-error probability $\rho_b<1-1/q$.
Specifically,
\begin{align}
\Pr[e_i^{(a)}=x]=
\begin{cases}
1-\rho_b, & x=0,\\[1mm]
\dfrac{\rho_b}{q-1}, &
x\in\mathbb{F}_q\setminus\{0\}.
\end{cases}
\end{align}
The channel errors are also assumed to be independent across
time. Furthermore, the received sequences are temporally aligned
across antennas, such that the unknown codeword-boundary offset
$\tau_0$ is common to all antennas.

To exploit the multiple-antenna observations, we employ
symbol-wise plurality combining. At each symbol
position, the receiver selects the most frequently observed field
element among the \(A\) antenna outputs to form a combined sequence.
If multiple field elements attain the same maximum frequency, a
predetermined tie-breaking rule is applied. The rank-increment
signature criterion is then applied to the combined sequence to
evaluate candidate parameter triples \((n',k',\tau')\).

\subsection{Symbol-wise Plurality-combining}
\label{subsec:majority_combining}

In the symbol-wise plurality-combining strategy, the received symbols from the \(A\) antennas are combined independently at each time index. The resulting sequence is
\begin{equation}
z_i
\sim
\operatorname{Unif}\left(
\operatorname{mode}
\{y_i^{(1)},\ldots,y_i^{(A)}\}
\right),
\quad i=1,\ldots,L,
\label{eq:symbolwise_majority}
\end{equation}
where \(\operatorname{mode}\) denotes the set of field elements having the highest occurrence count among the antenna observations. If multiple field elements achieve the maximum occurrence count, one of them is selected uniformly at random.

Assuming \ac{iid} QSCs across the antennas, the probability of correct symbol detection after combining is expressed as
\begin{align}\label{eq:qary_majority_correct_probability}
P_{\mathrm{c}}^{(A)}
=
\sum_{\substack{j_0+\cdots+j_{q-1}=A\\
j_0\geq \max\{j_1,\ldots,j_{q-1}\}}}
&\frac{1}{1+T(\mathbf{J})}
\frac{A!}{j_0!j_1!\cdots j_{q-1}!} \\ \nonumber 
&\times (1-\rho_b)^{j_0}
\left(\frac{\rho_b}{q-1}\right)^{A-j_0},
\end{align}
where $!$ is the factorial operator, \(j_0\) denotes the number of antennas that correctly receive
the transmitted symbol, and \(j_m\), \(m=1,\ldots,q-1\), denotes
the number of antennas that receive the \(m\)-th incorrect field
element. Accordingly, \(\mathbf{J}=(j_1,\ldots,j_{q-1})\)
collects the occurrence counts of the \(q-1\) incorrect field
elements, and 
\begin{equation}
T(\mathbf{J})
=
\sum_{m=1}^{q-1}\mathbf{1}_{\{j_m=j_0\}}.
\end{equation}
is the number of incorrect field elements tied with the transmitted symbol for the maximum occurrence count. The factor \(1/(1+T(\mathbf{J}))\) accounts for the probability that the transmitted symbol is selected uniformly from the \(1+T(\mathbf{J})\) tied plurality symbols. Thus, the expression includes both strict plurality wins and ties involving the transmitted symbol (The proof is provided in Appendix~\ref{app:qary_majority_probability}).

The effective symbol-error probability after combining is therefore
\begin{equation}
p_b^{(A)}=1-P_{\mathrm{c}}^{(A)}.
\label{eq:qary_majority_error_probability}
\end{equation}

For \(q=2\) and odd \(A\), ties cannot occur, and the expression reduces to the conventional binary majority-combining result
\begin{equation}
p_b^{(A)}
=
\sum_{j=(A+1)/2}^{A}
\binom{A}{j}
\rho_b^j(1-\rho_b)^{A-j}.
\end{equation}
For example, with \(A=3\) antennas, we have
$
p_b^{(3)}=3\rho_b^2-2\rho_b^3.
$

For a general field \(\mathbb{F}_q\), the improvement provided by symbol-wise plurality combining depends on the number of antennas, the field size, and the channel error probability. By reducing the effective symbol-error probability, combining can improve the reliability of the rank-increment signatures used for code identification and increase the probability of correctly identifying \((n,k,\tau_0)\).

For each candidate \((n',k',\tau')\), the observation matrices defined in \eqref{eq:async_observation_matrix} are constructed from the symbol-wise combined sequence \(\mathbf{z}\). These matrices are then used to estimate the rank-increment signature, identify candidate parameters, and resolve ambiguities according to Algorithms \ref{alg:async_identification} and \ref{alg:ambiguity_resolution}. The resulting procedure is summarized in
Algorithm~\ref{alg:async_majority}.

\begin{algorithm}[t]
\caption{Noisy Asynchronous Identification via Symbol-wise Plurality-combining}
\label{alg:async_majority}
\begin{algorithmic}[1]

\Require Received sequences $\{\mathbf{y}^{(a)}\}_{a=1}^{A}$,
number of antennas $A$, $n_{\min}=2$, $n_{\max}$,
observation length $L$, field size $q$,
and confidence level $1-\epsilon$.
\Ensure Identified parameters $(\hat n,\hat k,\hat\tau)$
and generator matrix $\hat{\mathbf G}$, or an identification-status message.

\State Compute the bite-wise plurality-combining sequence
$\mathbf{z}=(z_1,\ldots,z_L)$, where
\[
z_i
\sim
\operatorname{Unif}\left(
\operatorname{mode}
\{y_i^{(1)},\ldots,y_i^{(A)}\}
\right),
\quad i=1,\ldots,L.
\]

\State Apply Algorithm~\ref{alg:async_identification} to
$\mathbf{z}$ using the specified candidate block-length range,
field size, order, and target probability, obtaining the
candidate set $\mathcal{C}_{\mathrm{maj}}$.

\If{$\mathcal{C}_{\mathrm{maj}}=\emptyset$}
    \State \Return ``No feasible candidate''.
\Else
    \State Apply the candidate-wise generator-matrix
    reconstruction and validation procedure of
    Section~\ref{subsec:ambiguity_resolution} to
    $\mathcal{C}_{\mathrm{maj}}$, obtaining
    $\mathcal{C}_{\mathrm{valid}}$ and
    $\mathcal{C}_{\min}$.
    \If{$\mathcal{C}_{\mathrm{valid}}=\emptyset$}
        \State \Return ``No valid candidate''.
    \ElsIf{$|\mathcal{C}_{\min}|=1$}
        \State \Return $(\hat n,\hat k,\hat\tau,\hat{\mathbf G})$.
    \Else
        \State \Return ``Ambiguous identification''.
    \EndIf
\EndIf
\end{algorithmic}
\end{algorithm}

\subsection{Computational Complexity}
The computational complexity of the proposed identification algorithm consists of three main stages: rank-increment screening, generator-matrix reconstruction and validation, and multi-antenna symbol-wise plurality combining. Throughout this analysis, complexity is measured in arithmetic operations over the finite field \(\mathbb F_q\).

\subsubsection{Rank-Increment Screening}
For each candidate code length \(n'\in\{2,\ldots,n_{\max}\}\) and delay offset \(\tau'\in\{0,\ldots,n'-1\}\), the algorithm evaluates the ranks of the \(J_0^{(n')}\times\ell\) observation matrices for \(\ell=1,\ldots,n'\). Using Gaussian elimination, the computational cost of evaluating these ranks is bounded by
\begin{equation}
T_0(n')
=
\mathcal{O}\left(
J_0^{(n')}
\sum_{\ell=1}^{n'}
\min\left\{J_0^{(n')},\ell\right\}
\right).
\end{equation}

In addition, the rank of a \(J_1^{(n')}\times(n'+1)\) observation matrix is evaluated, with computational cost
\begin{equation}
T_1(n')
=
\mathcal{O}\left(
J_1^{(n')}(n'+1)
\min\left\{J_1^{(n')},n'+1\right\}
\right).
\end{equation}

Since each candidate code length has \(n'\) possible offsets, the total complexity of rank-increment screening is
\begin{align}
T_{\mathrm{rank}}
&=\mathcal{O}\Bigg(
\sum_{n'=2}^{n_{\max}} n'
\Bigg[
J_0^{(n')}
\sum_{\ell=1}^{n'}
\min\left\{J_0^{(n')},\ell\right\}
\nonumber\\
&+
J_1^{(n')}(n'+1)
\min\left\{J_1^{(n')},n'+1\right\}
\Bigg]
\Bigg).
\label{eq:rank_complexity}
\end{align}

Using \(J_0^{(n')}=\mathcal{O}(L/n')\) and \(J_1^{(n')}=\mathcal{O}(L/n')\), and upper-bounding the minimum terms by their respective column dimensions, we obtain the conservative bound
\begin{equation}
T_{\mathrm{rank}}=\mathcal{O}(Ln_{\max}^{3}).
\label{eq:rank_complexity_bound}
\end{equation}

\subsubsection{Generator-Matrix Reconstruction and Validation}

Let \(\mathcal C_{\mathrm{rank}}\) denote the set of candidate triples retained after rank-increment screening. For each candidate \(\theta=(n',k',\tau')\in\mathcal C_{\mathrm{rank}}\), define
$
J_\theta=\lfloor\frac{L-\tau'}{n'}\rfloor.
$

The reconstruction procedure first determines the systematic information matrix and subsequently estimates the parity submatrix. The computational cost of these operations, together with candidate validation through the reconstruction error, is bounded by
\begin{align}
T_{\mathrm{gen}}(\theta)
=\mathcal{O}\Big(
&J_\theta(k')^2+(k')^3
\nonumber\\
&+(J_\theta-k')k'(n'-k')
\Big).
\label{eq:generator_complexity}
\end{align}

Accordingly, the total complexity of generator-matrix reconstruction and validation is
$
T_{\mathrm{gen,total}}
=
\sum_{\theta\in\mathcal{C}_{\mathrm{rank}}}
T_{\mathrm{gen}}(\theta).
\label{eq:total_generator_complexity}
$
where the summation explicitly accounts for the number and dimensions of the candidates surviving rank screening.

\subsubsection{Multi-Antenna Combining and Overall Complexity}

The symbol-wise plurality-combining operation processes \(L\) received symbol positions across \(A\) receive antennas. Its computational complexity is \(\mathcal{O}(AL)\), since the occurrence counts of the \(q\) possible field elements are evaluated at each symbol position.

Combining the complexities of the three stages, the overall computational complexity of the proposed algorithm is
\begin{equation}
T_{\mathrm{total}}
=
\mathcal{O}\left(
Ln_{\max}^{3}
+
T_{\mathrm{gen,total}}
+
AL
\right).
\label{eq:overall_complexity}
\end{equation}

\section{Simulation Experiments}
This section presents a simulation-based performance evaluation of the proposed rank-increment signature-based method for blind identification of systematic linear block codes.

\subsection{Simulation Setup}
\label{sec:simulation_setup}

The simulation parameters are configured to evaluate the performance of the proposed blind systematic linear block code identification method under asynchronous reception and noisy observations. Unless otherwise specified, the following settings are adopted throughout the experiments.

The minimum and maximum candidate codeword lengths are set to \(n_{\min}=2\) and \(n_{\max}=50\), respectively. For each candidate codeword length \(n\), the information length \(k\) is constrained to satisfy
$
1\leq k<n-1.
$
All simulations are conducted over the binary field \(\mathbb{F}_2\). For each simulation configuration, \(1000\) independent Monte Carlo trials are performed. The parity-check matrices of the underlying linear block codes are randomly generated.

To investigate the impact of spatial diversity, we consider \(A\in\{3,5,7\}\) receive antennas. The observations at different receive antennas are assumed to undergo independent \ac{bsc}, each with crossover probability $\rho_b$. The rank-richness condition is evaluated with a target probability of \(1-\epsilon=0.999\), corresponding to \(\epsilon=0.001\).
The observation length is selected to ensure that the richness condition is satisfied for all candidate block lengths. Specifically, we consider $(J_1^{(n_{\rm max})}+1)n_{\max}$. When multiple candidates achieve the same minimum reconstruction error, i.e., \(|\mathcal C_{\min}|>1\), a tie-breaking rule is applied by selecting the candidate with the smallest block length \(n'\). This choice is motivated by the fact that smaller block lengths generally require smaller observation matrices, making the identification process potentially less susceptible to channel errors. A trial is counted as successful only if the selected candidate correctly identifies the code parameters and reconstructs the true generator matrix.

\begin{figure}[!t]
    \centering
    \includegraphics[width=0.8\linewidth]{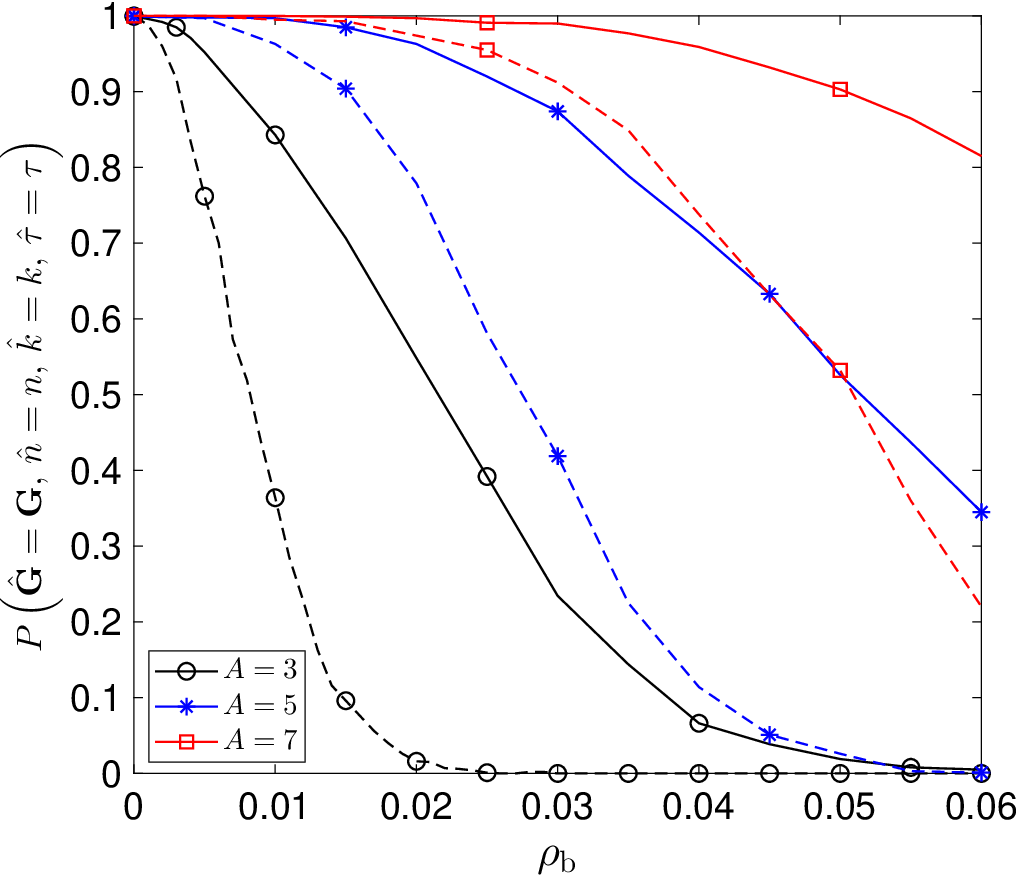}
    \caption{Performance of the proposed blind identification algorithm for two systematic linear block codes with parameters $(n,k,\tau)=(15,11,8)$ and $(40,20,15)$, employing randomly generated parity-check matrices, under different channel crossover probability, $\rho_b$. The solid and dashed lines correspond to $(n,k,\tau)=(15,11,8)$ and $(40,20,15)$, respectively.}
    \label{fig:rank}
\end{figure}

\subsection{Simulation Results}
The identification performance of the proposed symbol-wise plurality-combining approach is evaluated for two linear block codes, \((15,11,8)\) and \((40,20,15)\), under different channel error levels, $\rho_b$ as shown in Fig. 1. The results demonstrate that the proposed method can achieve a high probability of correct identification, particularly when a sufficient number of receive antennas is available. For both codes, increasing the number of receive antennas substantially improves identification reliability and enhances the robustness of the method against channel errors. 
Nevertheless, the performance depends on the code parameters, with the \((40,20,15)\) code exhibiting a more pronounced degradation as the channel error level increases.
This behavior can be partly explained by the increasing size of the observation matrices required for rank-increment evaluation. 
In particular, for the triple candidate $(n,k,\tau)$, the number of required received symbols is $L(n)=(J_1^{(n)}+1)n$, and the probability that the corresponding observation matrix is error-free is $(1-p_b^{(A)})^{L(n)}$; since \(J_1^{(n)}\) grows with \(n\), this probability decreases more rapidly with increasing channel error probability for larger block lengths.
These results demonstrate the benefits of exploiting spatial diversity through symbol-wise plurality-combining for improving the reliability of the proposed blind code identification method. However, residual errors may still occur after combining and lead to incorrect parameter identification.

Table~\ref{tab:comparison_rho} compares the probability of correct identification achieved by the proposed algorithm and the method in~[14] for two code configurations and different crossover probabilities, with a single receive antenna ($A=1$). For the $(15,11,8)$ code, the method in~[14] maintains a nearly constant identification probability as $\rho_b$ increases, whereas the performance of the proposed algorithm degrades with increasing channel errors. For the larger $(40,20,15)$ code, the proposed algorithm exhibits a similar degradation, with the probability of correct identification approaching zero at $\rho_b=10^{-2}$. Results for the method in~[14] are unavailable for this code because its high computational complexity makes the evaluation computationally infeasible. Overall, these results highlight a performance--complexity tradeoff: the proposed algorithm has lower computational complexity and can handle larger code configurations, whereas the method in~[14] achieves higher identification probabilities at moderate-to-high crossover probabilities for smaller block lengths. 

Table~\ref{tab:comparison_reference18} compares the probability of correct identification achieved by the proposed algorithm and the method in~[14] for different numbers of receive antennas, with a fixed crossover probability of $\rho_b=0.01$. For the $(15,11,8)$ code, the proposed algorithm benefits significantly from increasing the number of antennas, achieving a probability of correct identification of 0.999 with seven antennas. The method in~[14], in contrast, exhibits relatively stable performance across the considered antenna configurations. For the larger $(40,20,15)$ code, the proposed algorithm achieves a probability of correct identification of $0.955$ and $0.999$ with five and seven antennas, respectively. Results for the method in~[14] are unavailable for this code because its high computational complexity makes the evaluation computationally infeasible. These results demonstrate the benefit of multi-antenna reception in improving the identification performance of the proposed algorithm, particularly for larger code configurations.

\begin{table}[t]
\centering
\caption{Performance Comparison for $A=1$ and Different
Crossover Probabilities $\rho_b$.}
\label{tab:comparison_rho}
\renewcommand{\arraystretch}{1.15}
\begin{tabular}{c|c|cc}
\hline
Code $(n,k,\tau)$ & $\rho_b$ &
Proposed Algorithm & Reference~[14] \\
\hline
\multirow{5}{*}{$(15,11,8)$}
& $10^{-6}$ & 0.9990 & 0.9790 \\
& $10^{-5}$ & 0.9950 & 0.9790 \\
& $10^{-4}$ & 0.9450 & 0.9740 \\
& $10^{-3}$ & 0.5910 & 0.9740 \\
& $10^{-2}$ & 0.0040 & 0.9730 \\
\hline
\multirow{5}{*}{$(40,20,15)$}
& $10^{-6}$ & 0.9980 & -- \\
& $10^{-5}$ & 0.9670 & -- \\
& $10^{-4}$ & 0.7120 & -- \\
& $10^{-3}$ & 0.0290 & -- \\
& $10^{-2}$ & 0 & -- \\
\hline
\end{tabular}
\end{table}

\begin{table}[t]
\centering
\caption{Comparison of the Probability of Correct Identification for \ac{bsc} with $\rho_b=0.01$.}
\label{tab:comparison_reference18}
\renewcommand{\arraystretch}{1.15}
\begin{tabular}{c|c|cc}
\hline
Code $(n,k,\tau)$ & $A$ &
Proposed Algorithm & Reference~[14] \\
\hline
\multirow{5}{*}{$(15,11,8)$}
& 3 & 0.8480 & 0.9780 \\
& 5 & 0.9930 & 0.9275\\
& 7 & 0.9990 & 0.9810 \\
& 9 & 0.9990 & 0.9820 \\
\hline
\multirow{5}{*}{$(40,20,15)$}
& 3 & 0.3540 & -- \\
& 5 & 0.9550 & -- \\
& 7 & 0.9990 & -- \\
& 9 & 0.9990 & -- \\
\hline
\end{tabular}
\end{table}

\section{Conclusion}
This paper presented a rank-based framework for the blind identification
of systematic linear block codes over $\mathbb{F}_q$ without a predefined
codebook. Its central idea is that not only the existence of rank
deficiency, but also the positions at which the rank increases, carries
information about the code. Under the stated rank-richness condition, the
rank increments follow a periodic signature that reveals the block length
and dimension, and a finite-observation bound specifies how many rows
suffice to satisfy this condition with a prescribed probability. Combined
with offset search, parity-submatrix reconstruction, and residual-based
validation, the framework handles asynchronous observations with
complexity polynomial in the observation length and maximum block length.
Simulations show that the method is sensitive to channel errors with a
single antenna, but that symbol-wise plurality combining substantially
improves its reliability.

\appendices

\section{Proof of Theorem 1}\label{app:proof-theorem1}
Let $\ell=\alpha n+r$, $0\leq r<n$, and $\alpha\in\mathbb{N}_0$. 
Since the code is systematic, its generator matrix can be written as
${\bf G}=
\begin{bmatrix}
{\bf I}_k \ | \ {\bf P}
\end{bmatrix}$. 
and 
$
\operatorname{rank}_{\mathbb{F}_q}({\bf{G}})=k.
$
Let ${\bf G}_r={\bf G}(:,1:r)$
denote the submatrix consisting of the first $r$ columns of ${\bf{G}}$. 
Because ${\bf{G}}$ is systematic, its first $k$ columns form ${\bf I}_k$, and hence
\begin{equation}
\operatorname{rank}_{\mathbb{F}_q}({\bf G}_r)=\min\{r,k\}.
\end{equation}

For $\ell=\alpha n+r$, every row of ${{\bf R}}_n^{(J)}(\ell)$ contains $\alpha$
complete codewords followed by the first $r$ symbols of the next
codeword. Hence, using $\mathbf{c}_i=\mathbf{u}_i{\bf G}$, 
the matrix ${{\bf R}}_n^{(J)}(\ell)$ can be factorized as
\begin{equation}\label{eq_factorization}
{{\bf R}}_n^{(J)}(\ell)
=
{\bf{U}}_{\alpha}^{(J)}{\bf D}_{\alpha,r},
\end{equation}
where ${\bf{U}}_{\alpha}^{(J)}$ is the information-sequence matrix given in 
\eqref{information_matrix}, and 
\begin{equation}\label{eq_generator_matrix}
{\bf D}_{\alpha,r}
=
\operatorname{diag}
\left(
\underbrace{{\bf G},\ldots,{\bf G}}_{\alpha\text{ copies}},
{\bf G}_r
\right)
\in
\mathbb{F}_q^{(\alpha+1)k\times l}, 
\end{equation}
where $\operatorname{diag}(\cdot)$ denotes the diagonal operand. 
By the richness condition in \eqref{richness_condition}, 
since ${\bf U}_{\alpha}^{(J)}$ has $(\alpha+1)k$ columns, this implies
$
\ker({\bf U}_{\alpha}^{(J)})
=
\{\mathbf{0}\}, 
$
where $\ker(\cdot)$ operand is the kernel (or null space) of matrix ${\bf U}_{\alpha}^{(J)}$.

Consider an arbitrary vector $\mathbf{x}\in\mathbb{F}_q^\ell$. If
$
\mathbf{R}_n^{(J)}(\ell)\mathbf{x}=\mathbf{0},
$
then, by the factorization in \eqref{eq_factorization}, it follows that
$
\mathbf{U}_{\alpha}^{(J)}
\mathbf{D}_{\alpha,r}\mathbf{x}
=\mathbf{0}.
$
Since $\mathbf{U}_{\alpha}^{(J)}$ has a trivial null space, it follows that
$
\mathbf{D}_{\alpha,r}\mathbf{x}=\mathbf{0}.
$
Therefore,
\begin{align}
\ker\left(\mathbf{R}_n^{(J)}(\ell)\right)
\subseteq
\ker\left(\mathbf{D}_{\alpha,r}\right).
\end{align}
Conversely, if $\mathbf{D}_{\alpha,r}\mathbf{x}=\mathbf{0}$, then, by
\eqref{eq_factorization}, we have 
\begin{align}
\mathbf{R}_n^{(J)}(\ell)\mathbf{x}
=
\mathbf{U}_{\alpha}^{(J)}
\mathbf{D}_{\alpha,r}\mathbf{x}
=
\mathbf{0}.
\end{align}
Hence,
\begin{align}
\ker\left(\mathbf{D}_{\alpha,r}\right)
\subseteq
\ker\left(\mathbf{R}_n^{(J)}(\ell)\right).
\end{align}
Combining the two inclusions, we obtain
\begin{equation}
\ker\left(\mathbf{R}_n^{(J)}(\ell)\right)
=
\ker\left(\mathbf{D}_{\alpha,r}\right).
\label{eq:equal_kernels}
\end{equation}

Both $\mathbf{R}_n^{(J)}(\ell)$ and $\mathbf{D}_{\alpha,r}$ have $\ell$
columns. Therefore, by the rank--nullity theorem,
\begin{align}
\operatorname{rank}_{\mathbb{F}_q}
\left(\mathbf{R}_n^{(J)}(\ell)\right)
&=
\ell-
\dim\left(\ker\left(\mathbf{R}_n^{(J)}(\ell)\right)\right),
\\
\operatorname{rank}_{\mathbb{F}_q}
\left(\mathbf{D}_{\alpha,r}\right)
&=
\ell-
\dim\left(\ker\left(\mathbf{D}_{\alpha,r}\right)\right).
\end{align}
Since their null spaces are identical, as established in
\eqref{eq:equal_kernels}, their dimensions are equal. Consequently,
\begin{equation}
\operatorname{rank}_{\mathbb{F}_q}
\left(\mathbf{R}_n^{(J)}(\ell)\right)
=
\operatorname{rank}_{\mathbb{F}_q}
\left(\mathbf{D}_{\alpha,r}\right).
\label{eq:equal_ranks}
\end{equation}
Finally, since $\mathbf{D}_{\alpha,r}$ in
\eqref{eq_factorization} is block diagonal, its rank is the sum
of the ranks of its diagonal blocks. Thus,
\begin{align}
\operatorname{rank}_{\mathbb{F}_q}
\left(\mathbf{D}_{\alpha,r}\right)
&=
\alpha\operatorname{rank}_{\mathbb{F}_q}(\mathbf{G})
+
\operatorname{rank}_{\mathbb{F}_q}(\mathbf{G}_r)
\nonumber\\
&=
\alpha k+\min\{r,k\}.
\end{align}
Combining this result with \eqref{eq:equal_ranks}, we obtain
\begin{equation}
\rho_n(\ell)
=
\operatorname{rank}_{\mathbb{F}_q}
\left(\mathbf{R}_n^{(J)}(\ell)\right)
=
\alpha k+\min\{r,k\},
\label{eq:rank_function}
\end{equation}
where $\ell=\alpha n+r$ and $0\leq r<n$.

For $0\leq r<n-1$, the rank increment is given by
\begin{align}
\Delta\rho_n(\ell)
&=
\rho_n(\ell+1)-\rho_n(\ell)
\nonumber\\
&=
\alpha k+\min\{r+1,k\}
-
\left(\alpha k+\min\{r,k\}\right)
\nonumber\\
&=
\min\{r+1,k\}-\min\{r,k\}
\nonumber\\
&=
\begin{cases}
1, & 0\leq r<k,\\
0, & k\leq r<n-1.
\end{cases}
\label{eq:rank_increment_intermediate}
\end{align}

For the boundary case $r=n-1$, we have $\ell=\alpha n+n-1$ and
$\ell+1=(\alpha+1)n$. Thus,
\begin{align}
\Delta\rho_n(\ell)
&=
\rho_n((\alpha+1)n)
-
\rho_n(\alpha n+n-1)
\nonumber\\
&=
(\alpha+1)k
-
\left(\alpha k+\min\{n-1,k\}\right).
\end{align}
Since the code is nontrivial and systematic, $0<k<n$, which implies
$\min\{n-1,k\}=k$. Consequently,
$
\Delta\rho_n(\ell)=0.
$
Combining the two cases, the rank-increment sequence is given by \eqref{rank_richness}.

\section{Proof of Theorem 2}\label{appendix b}

We first characterize the event of rank deficiency. Since
$\mathbf U_{\alpha}^{(J)}$ has $d=(\alpha+1)k$ columns,
\begin{align}
\operatorname{rank}_{\mathbb{F}_q}
\left(\mathbf U_{\alpha}^{(J)}\right)<d
\end{align}
if and only if there exists a nonzero vector
$\mathbf z\in\mathbb F_q^d$ such that
\begin{align}
\mathbf U_{\alpha}^{(J)}\mathbf z=\mathbf 0.
\end{align}
For a fixed nonzero $\mathbf z$, partition it into $\alpha+1$ blocks of
length $k$ as
\begin{equation}
\mathbf z=
\begin{bmatrix}
\mathbf a_0\\
\mathbf a_1\\
\vdots\\
\mathbf a_\alpha
\end{bmatrix},
\qquad
\mathbf a_j\in\mathbb F_q^k.
\end{equation}
Since $\mathbf z\neq\mathbf 0$, at least one block is nonzero. Define
\begin{equation}
t=\max\{j:\mathbf a_j\neq\mathbf 0\}.
\end{equation}
Hence,
\begin{align}
\mathbf a_t\neq\mathbf 0,
\qquad
\mathbf a_{t+1}=\cdots=\mathbf a_\alpha=\mathbf 0.
\end{align}

The condition
$\mathbf U_{\alpha}^{(J)}\mathbf z=\mathbf 0$ is therefore equivalent
to the $J$ equations
\begin{equation}
\sum_{j=0}^{t}
\mathbf u_{i+j}\mathbf a_j
=0,
\qquad i=1,\ldots,J.
\label{eq:proof_equations}
\end{equation}
Equivalently,
\begin{equation}
\mathbf u_{i+t}\mathbf a_t
=
-\sum_{j=0}^{t-1}
\mathbf u_{i+j}\mathbf a_j.
\label{eq:proof_recursive}
\end{equation}
Define
\begin{equation}
z_i
=
-\sum_{j=0}^{t-1}
\mathbf u_{i+j}\mathbf a_j.
\end{equation}
Conditioned on
$\mathbf u_1,\ldots,\mathbf u_{i+t-1}$, the quantity $z_i$ is fixed,
whereas $\mathbf u_{i+t}$ remains uniformly distributed over
$\mathbb F_q^k$ because the information vectors are i.i.d.

Since $\mathbf a_t\neq\mathbf 0$, the mapping
$
\mathbf u_{i+t}
\mapsto
\mathbf u_{i+t}\mathbf a_t
$
is a nonzero linear functional from $\mathbb F_q^k$ to $\mathbb F_q$.
Consequently, for every fixed $z_i\in\mathbb F_q$, the equation
$
\mathbf u_{i+t}\mathbf a_t=z_i
$
has exactly $q^{k-1}$ solutions in $\mathbb F_q^k$. Hence,
\begin{equation}
\Pr\!\left[
\mathbf u_{i+t}\mathbf a_t=z_i
\,\middle|\,
\mathbf u_1,\ldots,\mathbf u_{i+t-1}
\right]
=
\frac{q^{k-1}}{q^k}
=
\frac{1}{q}.
\label{eq:conditional_probability}
\end{equation}
Importantly, this argument does not require the rows of
$\mathbf U_{\alpha}^{(J)}$ to be independent. Although consecutive rows
overlap, each equation in \eqref{eq:proof_equations} introduces the new
independent random vector $\mathbf u_{i+t}$.
Let
\begin{align}
E_i
=
\left\{
\sum_{j=0}^{t}
\mathbf u_{i+j}\mathbf a_j=0
\right\}.
\end{align}
Then, by using \eqref{eq:conditional_probability}, we have 
$
\Pr[E_i\mid E_1,\ldots,E_{i-1}]
=
q^{-1}.
$
By employing the chain rule, we can write 
\begin{align}
\Pr\!\left[
\mathbf U_{\alpha}^{(J)}\mathbf z=\mathbf 0
\right]
&=
\Pr[E_1\cap\cdots\cap E_J]\\ \nonumber 
&=
\prod_{i=1}^{J}
\Pr[E_i\mid E_1,\ldots,E_{i-1}]
=
q^{-J}.
\label{eq:fixed_z_probability}
\end{align}
Thus, for every fixed nonzero
$\mathbf z\in\mathbb F_q^d$,
\begin{equation}
\Pr\!\left[
\mathbf U_{\alpha}^{(J)}\mathbf z=\mathbf 0
\right]
=q^{-J}.
\end{equation}

Rank deficiency occurs if at least one nonzero vector belongs to the
null space of $\mathbf U_{\alpha}^{(J)}$. Hence, by the union bound,
\begin{align}
\Pr\!\left[
\operatorname{rank}
\left(\mathbf U_{\alpha}^{(J)}\right)<d
\right] \nonumber 
&=
\Pr\!\left[
\bigcup_{\mathbf z\in\mathbb F_q^d\setminus\{\mathbf0\}}
\left\{
\mathbf U_{\alpha}^{(J)}\mathbf z=\mathbf0
\right\}
\right]\\ \nonumber 
&\leq
\sum_{\mathbf z\in\mathbb F_q^d\setminus\{\mathbf0\}}
\Pr\!\left[
\mathbf U_{\alpha}^{(J)}\mathbf z=\mathbf0
\right]\\
&=
(q^d-1)q^{-J}.
\end{align}
Therefore,
\begin{equation}
\Pr\!\left[
\operatorname{rank}
\left(\mathbf U_{\alpha}^{(J)}\right)=d
\right]
\geq
1-(q^d-1)q^{-J}.
\end{equation}

To guarantee a rank-richness probability of at least $1-\epsilon$, it is
sufficient to have
$
1-(q^d-1)q^{-J}\geq1-\epsilon,
$
which is equivalent to
$
(q^d-1)q^{-J}\leq\epsilon.
$
Thus,
\begin{equation}
J\geq
\log_q\left(
\frac{q^d-1}{\epsilon}
\right).
\end{equation}
Since $J$ must be an integer and full column rank $U_{\alpha}^{(J)}$ requires
$J\geq d$, the sufficient condition is given in \eqref{eq:finite_J_richness_condition}.

\section{}
\label{app:qary_majority_probability}

Without loss of generality, assume that the transmitted symbol is \(c_i=0\), since the $q$-ary symmetric channel is invariant with respect to the transmitted symbol. Define \(j_0\) as the number of antennas that correctly receive the transmitted symbol and \(j_m\), \(m=1,\ldots,q-1\), as the number of antennas that receive the \(m\)-th incorrect field element. These occurrence counts satisfy
$
\sum_{m=0}^{q-1}j_m=A.
$
Since the channel errors are independent across antennas, the probability of observing a particular count vector \(\mathbf J=(j_0,\ldots,j_{q-1})\) follows a multinomial distribution:
\begin{align}
\Pr[\mathbf J]
=
\frac{A!}{j_0!j_1!\cdots j_{q-1}!}
(1-\rho_b)^{j_0}
\left(\frac{\rho_b}{q-1}\right)^{A-j_0}.
\end{align}

The transmitted symbol can be selected by the plurality-combining rule only if its occurrence count is at least as large as that of every incorrect field element, i.e.,
\begin{align}
j_0\geq \max\{j_1,\ldots,j_{q-1}\}.
\end{align}
When this condition holds, the number of incorrect field elements tied with the transmitted symbol for the maximum occurrence count is
$
T(\mathbf J)
=
\sum_{m=1}^{q-1}\mathbf 1_{\{j_m=j_0\}}.
$
Hence, there are \(1+T(\mathbf J)\) field elements sharing the maximum occurrence count. Since ties are resolved by uniformly selecting one of these elements, the conditional probability of correctly selecting the transmitted symbol, given \(\mathbf J\), is
\begin{align}
\Pr[\text{correct detection}\mid\mathbf J]
=
\frac{1}{1+T(\mathbf J)}.
\end{align}
If \(j_0<\max\{j_1,\ldots,j_{q-1}\}\), the transmitted symbol cannot be selected, and the conditional probability of correct detection is zero.

Applying the law of total probability and summing over all possible occurrence-count vectors therefore gives
\[
\begin{aligned}
P_{\mathrm c}^{(A)}
&=
\sum_{\substack{j_0+\cdots+j_{q-1}=A\\
j_0\geq\max\{j_1,\ldots,j_{q-1}\}}}
\Pr[\text{correct detection}\mid\mathbf J]
\Pr[\mathbf J]\\
\end{aligned}
\]
which results in \eqref{eq:qary_majority_correct_probability}.

\balance


\end{document}

%% file: abbreviations.tex
\usepackage{acronym}  
\acrodef{ldpc}[LDPC]{low-density parity-check}
\acrodef{iid}[i.i.d.]{independent and identically distributed}
\acrodef{bsc}[BSC]{Binary Symmetric Channel}
\acrodef{gcd}[GCD]{Greatest Common Divisor}
\acrodef{ransac}[RANSAC]{Random Sample Consensus}